\documentclass[aps,prl,reprint,amsmath,amssymb,floatfix,superscriptaddress]{revtex4-2}
\usepackage{amsmath,amssymb,bm}
\usepackage{braket}
\usepackage{graphicx}
\usepackage{booktabs}
\usepackage{array}
\usepackage{multirow}

\graphicspath{{./plot/}}

\begin{document}

\title{Interatomic Spin–Orbit Coupling Controls Floquet Spin Splitting and Multiple Topological Transitions}
\author{Runhan Li}
\affiliation{D\'epartement de Physique et Institut Quantique, Universit\'e de Sherbrooke, Sherbrooke, J1K 2R1, Qu\'ebec, Canada.}
\author{Ying Dai}
\author{Chengwang Niu}
\affiliation{School of Physics, State Key Laboratory of Crystal Materials, Shandong University, Jinan 250100, China}
\author{Maia G. Vergniory}
\affiliation{D\'epartement de Physique et Institut Quantique, Universit\'e de Sherbrooke, Sherbrooke, J1K 2R1, Qu\'ebec, Canada.}
\affiliation{Donostia International Physics Center, Paseo Manuel de Lardizabal 4, 20018 Donostia-San Sebastian, Spain.}
\affiliation{Regroupement Qu\'eb\'ecois sur les Mat\'eriaux de Pointe (RQMP), Quebec H3T 3J7, Canada}
\date{\today}

\begin{abstract}
The microscopic form of spin--orbit coupling (SOC) can play 
a qualitatively different role in equilibrium and periodically 
driven systems. Using an extended Slater--Koster formalism, 
we construct a multiorbital tight-binding model for buckled 
honeycomb monolayers incorporating both onsite and interatomic 
SOC. Under circularly polarized light, we find two distinct 
topological transition pathways depending on the initial 
equilibrium topology: a higher-order topological insulator 
undergoes successive transitions into Chern insulating phases 
with Chern numbers $|C|=1$ and $|C|=2$, whereas a quantum 
spin Hall insulator undergoes a direct transition into a 
$|C|=2$ phase. While onsite SOC primarily governs the 
equilibrium topology, interatomic SOC can substantially 
enhance light-induced spin splitting and alter the topological 
transition pathway. A minimal symmetry-constrained Floquet $k\cdot p$ model reveals that, to leading order in $1/\Omega$ and for weak SOC, the spin splitting induced by onsite SOC alone emerges at quadratic order, whereas interatomic SOC contributes already at linear order. First-principles calculations for Bi and SbBi 
monolayers reproduce the distinct transition pathways. 
Our findings demonstrate how microscopic SOC terms that 
play a secondary role in equilibrium can qualitatively 
reshape the Floquet response, highlighting the importance 
of the microscopic form of SOC in light-induced control 
of electronic topology and spin splitting.
\end{abstract}

\maketitle

\textit{Introduction.---}
Light provides a powerful route for realizing and controlling topological states that are difficult to obtain in equilibrium~\cite{oka2019floquet,rudner2020band, bao2021lightinduced, delatorre2021colloquium, gomez-leon2013floquetbloch,goldman2014periodically, liu2023floquet}. Under periodic light driving, the electronic structure can be reshaped, leading to gap openings, band inversions, and topological phase transitions~\cite{inoue2010photoinduced, kundu2014effective, ezawa2013photoinduced, jotzu2014experimental, 
struck2012tunable, kong2022floquet, peng2024photoinduced,li2025lightinduced,
wang2018lightinduced}. Floquet topological phases driven by circularly polarized light (CPL) have attracted considerable attention because the drive can break symmetries and enable ultrafast control of quantum states~\cite{harper2020topology,trevisan2022bicircular, chan2016when,hubener2017creating,ito2023buildup, ghorashi2025dynamical,pan2025floquetinduced, kitagawa2011transport,yan2016tunable}. Light--matter interactions can give rise to nonequilibrium phenomena such as light-induced anomalous Hall responses, optical Stark effects, nonlinear optical responses, and chirality-dependent photocurrents~\cite{rechtsman2013photonic, grushin2014floquet, hu2020dynamical,morimoto2016topological,mciver2012control, wang2018lightinduced, hubener2017creating,liu2018photoinduced, ezawa2013photoinduced, trevisan2022bicircular, kundu2014effective, mciver2020lightinduced, yu2021dynamical}. In two-dimensional (2D) topological materials, these nonequilibrium responses can depend on the interplay among spin, orbital, and valley degrees of freedom and on the associated Berry curvature~\cite{xiao2012coupled,xiao2010berry, xiao2007valleycontrasting,zeng2012valley, wu2013electrical,cysne2021disentangling, canonico2020orbital}. Experimentally, pseudospin-selective Floquet band engineering in black phosphorus, as well as the direct observation of Floquet–Bloch states and light-induced anomalous Hall transport in graphene, have provided experimental evidence for Floquet-engineered electronic states in realistic quantum materials\cite{zhou2023pseudospinselective,zhou2023floquet, choi2025observation, merboldt2025observation, wang2026observation,mciver2020lightinduced, ito2023buildup}. Consequently, establishing microscopic models for realistic material platforms and clarifying the physical mechanisms underlying light-induced topological phase transitions have become important topics in Floquet topological physics.

2D nonmagnetic materials provide an especially attractive platform for Floquet topological control because they avoid the additional complexity associated with magnetic order, allowing the light field itself to play the dominant role in topology engineering~\cite{gibertini2019magnetic, bao2021lightinduced, peng2024photoinduced, li2025lightinduced}. At the same time, low-dimensional quantum confinement, tunable lattice symmetry, and the interplay between orbital degrees of freedom and spin--orbit coupling (SOC) enable 2D materials to host rich and closely related topological phases~\cite{hasan2010colloquium, qi2011topological, chiu2016classification,bradlyn2017topological, kurpas2019spinorbit,nouri2018topological, huang2022higherorder,radha2020topological}. Among group-V monolayers with buckled honeycomb lattices, bismuth-based systems are widely regarded as representative large-gap quantum spin Hall insulators~\cite{reis2017bismuthene, li2018theoretical, li2014edge,nouri2018topological,zhang2012topological}, whereas antimony-based monolayers are closely associated with higher-order topology and corner states~
\cite{radha2020buckled, huang2022higherorder, benalcazar2017quantized,benalcazar2019quantization, schindler2018higherordera, schindler2019fractional, chuang2013tunable,zhao2015straindriven}. These features make 2D nonmagnetic monolayers promising platforms for controllable light-induced topological phase transitions.

Although onsite SOC is commonly included in tight-binding (TB) models, interatomic spin-dependent hopping has received comparatively less attention~\cite{kato2025interatomic, bihlmayer2022rashbalike}. Unlike purely local atomic SOC, interatomic SOC is explicitly momentum dependent and therefore couples differently to the electromagnetic field under periodic driving. Here, we investigate how the microscopic form of SOC affects light-induced spin splitting and Floquet topological transitions. Recently, an extended Slater--Koster (SK) formalism was developed to provide a unified microscopic description of interatomic SOC in multiorbital, multi-atomic systems~\cite{slater1954simplified, kato2025interatomic}. Using this framework, we construct a spinful TB model on a buckled honeycomb lattice incorporating both SOC mechanisms and combine it with first-principles calculations for 2D group-V monolayers. Under CPL, the model exhibits successive transitions from the higher-order topological phase, with the magnitude of the Chern number increasing from $|C|=0$ to $1$ and then to $2$, whereas the quantum spin Hall phase undergoes a single transition to $C=2$. To analyze the accompanying spin splitting, we construct a minimal symmetry-constrained Floquet $k\cdot p$ model incorporating both SOC mechanisms. Within this model, the weak-SOC expansion at leading order in $1/\Omega$ contains a term linear in the interatomic SOC strength, whereas the onsite-only contribution begins quadratically. This distinct perturbative hierarchy highlights how interatomic SOC, despite its limited influence on the equilibrium topology of the systems considered, can qualitatively modify their Floquet response. Our results thus demonstrate the importance of the microscopic form of SOC in Floquet engineering of multiorbital systems.

\textit{Results.---}
The SK method has long been a standard approach for constructing multiorbital TB models and describing crystal band structures and orbital hybridization~\cite{slater1954simplified}. In its conventional form, the SK parametrization describes spin-independent hopping terms and therefore cannot capture the spin-dependent hopping generated by interatomic SOC. Recently, a general extended SK formalism was proposed for constructing spinful TB models in multiorbital and multi-atomic systems, providing a powerful tool for studying SOC-dominated phenomena~\cite{kato2025interatomic}. Following this formalism, we construct a spinful TB model for a buckled honeycomb monolayer based on the $p_x$, $p_y$, and $p_z$ orbitals. The Hamiltonian is written as
\begin{align}
\label{eq:ham}
H&=H_{\mathrm{on}} + H_{0} + H_{\mathrm{SOC}}^{\mathrm{o}} + H_{\mathrm{SOC}}^{\mathrm{i}} \nonumber \\
&= \sum_{j,\mu,\sigma}\epsilon_{\mu} c_{j\mu\sigma}^{\dagger}c_{j\mu\sigma}
\nonumber\\
&\quad + \sum_{j,j',\mu,\mu',\sigma}t_{\mu;\mu'}(\boldsymbol{R}_{jj'})c_{j\mu\sigma}^{\dagger}c_{j'\mu'\sigma}
\nonumber\\
&\quad + \lambda_{\mathrm{soc}}\sum_{j}\boldsymbol{S}_{j}\cdot\boldsymbol{L}_{j}
\nonumber\\
&\quad + \sum_{j,j',\mu,\mu',\sigma,\sigma'}
c_{j\mu\sigma}^{\dagger}\left[i\boldsymbol{\lambda}_{\mu;\mu'}(\boldsymbol{R}_{jj'})\cdot\boldsymbol{\sigma}\right]_{\sigma\sigma'}c_{j'\mu'\sigma'}.
\end{align}
Here $j$ labels the lattice sites, $\mu \in \{x,y,z\}$ labels the $p$ orbitals, and $\sigma$ denotes the spin degree of freedom. The operators $c_{j\mu\sigma}^{\dagger}$ and $c_{j\mu\sigma}$ create and annihilate, respectively, an electron with orbital $\mu$ and spin $\sigma$ at site $j$. In Eq.~(\ref{eq:ham}), $H_{\mathrm{on}}$ denotes the onsite energy term, $H_{0}$ is the conventional spin-independent SK hopping term, $H_{\mathrm{SOC}}^{\mathrm{o}}$ is the onsite SOC term, and $H_{\mathrm{SOC}}^{\mathrm{i}}$ describes the interatomic spin-dependent hopping generated by SOC. Detailed information on the TB model is provided in Sec.~S1 of the Supplemental Material~\cite{supplemental}.

\begin{figure}[t]
	\centering
	\includegraphics[width=0.48\textwidth]{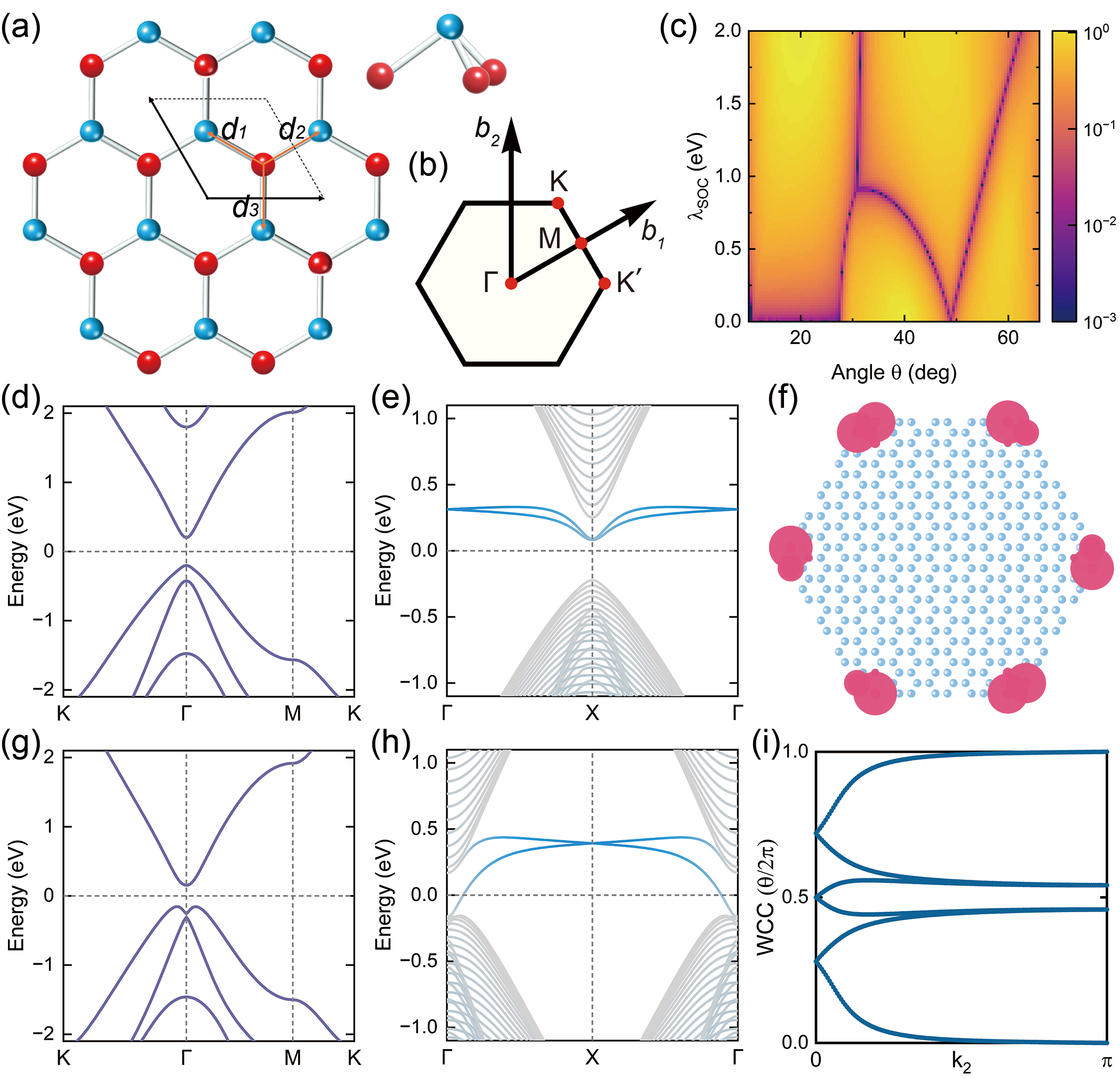}
	\caption{(a) Schematic of the TB model on a buckled honeycomb lattice. The red and blue spheres denote the two sublattices located at different heights, and $\mathbf{d}_1$, $\mathbf{d}_2$, $\mathbf{d}_3$ represent nearest-neighbor bond vectors, respectively. (b) First Brillouin zone with the high-symmetry points. (c) Phase diagram of the TB model as functions of the buckling angle and the onsite SOC strength, where the color scale denotes the global band gap. (d, g) Band structures for $\lambda_{\mathrm{soc}} = 0.4$ and $1.2$, respectively. (e, h) Corresponding ribbon spectra for $\lambda_{\mathrm{soc}} = 0.4$ and $1.2$, showing floating edge states and helical edge states, respectively. (f) Charge distributions of hexagonal nanoflake of the TB model at $\lambda_{\mathrm{soc}} = 0.4$. (i) Evolution of the Wannier charge centers (WCCs) for $\lambda_{\mathrm{soc}} = 1.2$, yielding $Z_2 = 1$.}
	\label{fig:fig1}
\end{figure}

Keeping only the nearest-neighbor hopping, the model contains eight independent parameters: two onsite energies, two spin-independent hopping parameters $V_{pp\sigma}$ and $V_{pp\pi}$, the onsite SOC strength $\lambda_{\mathrm{soc}}$, two interatomic SOC parameters $K_{pp\sigma}$ and $K'_{pp\pi}$, and the buckling angle $\theta$. To illustrate the equilibrium topological phases, Fig.~\ref{fig:fig1} presents the global bulk gap as a function of $\lambda_{\mathrm{soc}}$ and $\theta$ while the other hopping parameters are fixed. The interplay between buckling and SOC determines the phase boundary between the higher-order topological insulator (HOTI) and quantum spin Hall (QSH) phases. We focus on the range of $\theta$ from $30^\circ$ to $40^\circ$, which is representative of buckled group-V honeycomb monolayers such as Antimonene~\cite{zhang2015atomically, nouri2018topological, radha2020topological}. As $\lambda_{\mathrm{soc}}$ increases, the bulk gap closes and reopens, signaling a topological phase transition. Figures~\ref{fig:fig1}(d) and \ref{fig:fig1}(g) show representative band structures in the HOTI and QSH regions of the phase diagram, respectively. In the region with relatively weak onsite SOC, the ribbon spectrum contains a pair of floating edge states, and the in-gap eigenstates of a hexagonal nanodisk are localized at the corners, consistent with the HOTI phase~\cite{benalcazar2017quantized, schindler2018higherordera, radha2020buckled}. As $\lambda_{\mathrm{soc}}$ increases, a band inversion occurs at $\Gamma$ and the system enters a QSH phase. This topological character is further confirmed by the evolution of the Wannier charge centers (WCCs), which yields $Z_{2}=1$, consistent with the gapless helical edge states in the ribbon spectrum~\cite{taherinejad2014wannier, gresch2017z2pack}. As shown in Fig.~S1, the equilibrium topological phase boundary is governed mainly by onsite SOC, with interatomic SOC producing only a minor modification.

\begin{figure*}[t]
	\centering
	\includegraphics[width=0.85\textwidth]{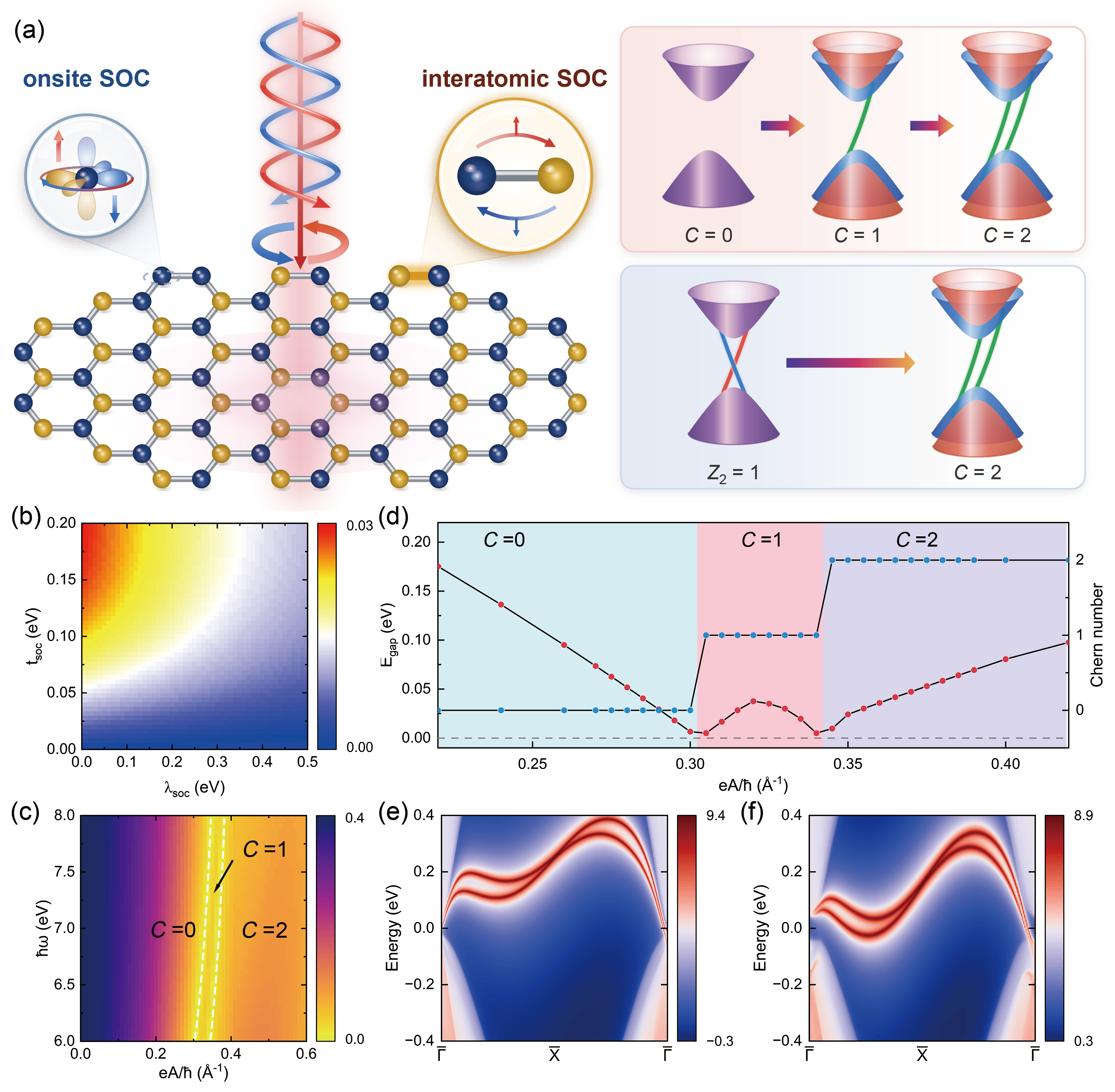}
	\caption{(a) Schematic illustration of light-induced spin splitting and topological transitions with tunable Chern numbers. (b) Contour distributions of the light-induced spin-splitting energy of the lowest conduction band at the $\Gamma$ point in the HOTI phase as functions of the onsite SOC $\lambda_{\mathrm{soc}}$ and the interatomic SOC $t_{\mathrm{soc}}$, under right-circularly polarized light (RCPL) with fixed $\hbar\omega = 6$ eV and $eA/\hbar = 0.2~\text{\AA}^{-1}$. (c) Topological phase diagram for an initial HOTI phase as a function of light amplitude and frequency; the color scale denotes the global bulk gap, and the dashed lines mark the phase boundaries between regions with different Chern numbers. (d) Global gap and Chern number versus light amplitude at fixed frequency for an initial HOTI phase. (e, f) Edge spectra of the driven model for an initial HOTI phase in the $|C| = 1$ and $|C| = 2$ regions, respectively.}
	\label{fig:fig2}
\end{figure*}

We next investigate the effect of right-circularly polarized light (RCPL) with a time-dependent
vector potential $\boldsymbol{A}=A\left[\cos (\omega t) \mathbf{e}_1+ \sin (\omega t) \mathbf{e}_2\right]$ on the model, where $A$ and $\omega$ are the amplitude and frequency of vector potential~\cite{goldman2014periodically, eckardt2015highfrequency, oka2019floquet}. We first focus on the HOTI phase, where the system has a relatively small gap at the $\Gamma$ point, making it suitable for observing the light-driven evolution of the band structure. CPL breaks time-reversal symmetry, allowing SOC to lift the spin degeneracy at and around the $\Gamma$ point. Figure~\ref{fig:fig2}(b) shows the spin-splitting energy at the $\Gamma$ point as a function of the onsite and interatomic SOC strengths under a fixed light field. The results show that interatomic SOC provides the dominant contribution to the light-induced spin splitting in the parameter range considered, whereas the onsite SOC alone gives a much smaller but finite splitting. Thus, a model containing only the onsite SOC term may still reproduce the equilibrium topological phase, but can substantially underestimate the light-induced spin splitting.

When both onsite and interatomic SOC are included, Fig.~\ref{fig:fig2}(c) shows the light-driven phase diagram obtained from the global band gap as a function of light amplitude and driving frequency. With increasing light amplitude, the gap closes and reopens twice near the $\Gamma$ point, producing a stepwise change in the magnitude of the Chern number, increasing from $|C|=0$ to $|C|=1$ and then to $|C|=2$, as further illustrated in Fig.~\ref{fig:fig2}(d) at a fixed driving frequency. The corresponding edge spectra in Figs.~\ref{fig:fig2}(e) and~\ref{fig:fig2}(f) exhibit one and two chiral edge modes after the first and second transitions, respectively. These results demonstrate that, starting from a HOTI phase, CPL can induce multiple Floquet topological transitions and provides an effective control of both the Chern number and the number of chiral edge modes. Left-circularly polarized light (LCPL) reverses the chirality of the edge modes, as shown in Fig.~S4. Interatomic SOC strongly enhances the light-induced spin splitting and also substantially modifies the Floquet band evolution. The successive light-induced topological transitions are absent when interatomic SOC is neglected in the present parameter regime, as shown in Fig.~S3. Thus, although interatomic SOC only weakly affects the equilibrium topology, it can be essential for capturing the light-driven response.

\begin{figure}[t]
	\centering
	\includegraphics[width=0.48\textwidth]{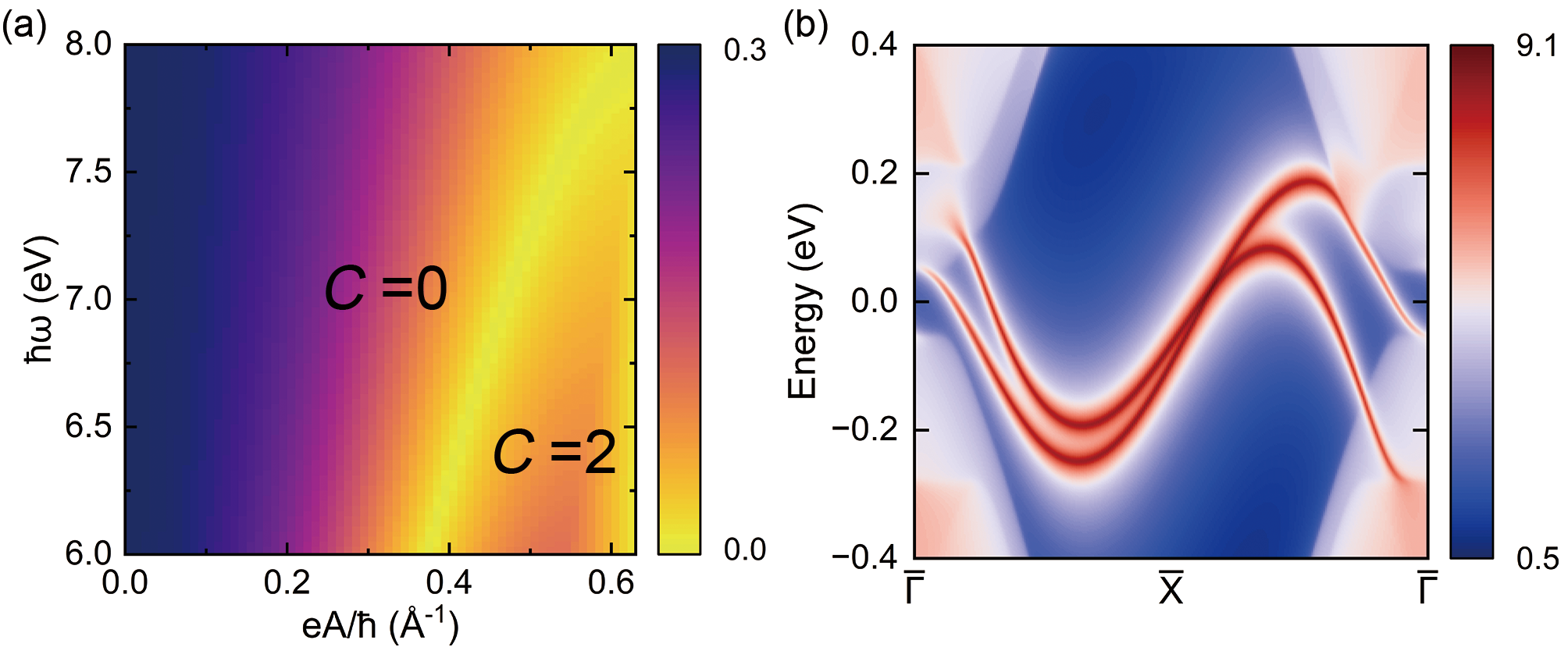}
	\caption{{(a) Topological phase diagram of the TB model for an initial QSH phase as a function of light amplitude and frequency, with the color scale denoting the global bulk gap. (b) Edge spectrum of the TB model for an initial QSH phase under RCPL in the $C = 2$ region.}}
	\label{fig:fig3}
\end{figure}

We next investigate the effect of CPL on the topological phases of the system when the equilibrium phase is the QSH phase. In contrast to the initial HOTI phase, the QSH phase undergoes a single gap-closing and reopening process, evolving directly from a $Z_2=1$ insulator into a Chern insulator with $C=2$, as shown in Fig.~\ref{fig:fig3}(a). After entering this light-induced topological phase, the edge spectrum in Fig.~\ref{fig:fig3}(b) exhibits two chiral edge states.

To clarify the microscopic origin of the different SOC contributions to the light-induced spin splitting, we construct a minimal symmetry-constrained spinful 12-band $k\cdot p$ model around the $\Gamma$ point. In the basis $\lvert \xi,p_\alpha,\sigma\rangle$, where $\xi=\pm$ labels the inversion eigenvalue, $\alpha=x,y,z$ the orbital, and $\sigma=\uparrow,\downarrow$ the spin, the Hamiltonian up to first order in the in-plane momentum is
\begin{align}
&H_{12}(\mathbf{k})\nonumber\\
&=
\Delta_{\rm cf}L_z^2+\Delta_\mu\mu_z+\Delta_{\mu L}\mu_zL_z^2
\nonumber\\
&+\lambda_{\rm on}\mathbf{L}\cdot\mathbf{S}
\nonumber\\
&+\mu_y\Big[
v_1(k_xQ_{zx}+k_yQ_{zy})
+v_2(k_xQ_d-k_yQ_{xy})
\Big]
\nonumber\\
&+t_{\rm soc}\mu_y\Big[
L_z(k_xS_x+k_yS_y)
+S_z(k_xL_x+k_yL_y)
\nonumber\\
&\quad
+k_x(L_xS_x-L_yS_y)
-k_y(L_xS_y+L_yS_x)
\Big].
\label{eq:kp12_main}
\end{align}
Here $\mu_i$ act in the inversion-sector space, $L_i$ and $S_i$ are the orbital and spin angular-momentum operators, and $Q_{xy}=\{L_x,L_y\}/2$, $Q_{zx}=\{L_z,L_x\}/2$, $Q_{zy}=\{L_z,L_y\}/2$, and $Q_d=(L_x^2-L_y^2)/2$. The parameters $\Delta_{\rm cf}$, $\Delta_\mu$, and $\Delta_{\mu L}$ describe the crystal-field splitting, the energy offset between the even- and odd-parity states, and orbital-dependent splitting, respectively, while $v_1$ and $v_2$ characterize spin-independent momentum-dependent couplings. The atomic onsite SOC is controlled by $\lambda_{\rm on}$, whereas $t_{\rm soc}$ characterizes the momentum-dependent interatomic SOC terms included in the minimal model. A representative parameter set and the full symmetry construction are given in the Supplemental Material.

CPL is introduced through the Peierls substitution $\mathbf{k}\rightarrow\mathbf{k}+e\mathbf{A}(t)/\hbar$, with $\mathbf{A}(t)=A(\cos\omega t,\eta\sin\omega t)$ and helicity $\eta=\pm1$. We define $\mathcal A=eA/\hbar$ and denote the photon energy by $\Omega=\hbar\omega$. In the high-frequency regime, we retain the leading correction $H_F\simeq H_0+[H_{+1},H_{-1}]/\Omega$~\cite{goldman2014periodically,eckardt2015highfrequency}. We first derive the effective Floquet Hamiltonian in the full 12-band space and subsequently project it onto the low-energy conduction and valence doublets, obtaining the four-band Floquet $k\cdot p$ Hamiltonian
\begin{align}
H_F(\mathbf{k})
={}&
\operatorname{diag}(E_c,E_c,E_v,E_v)
+v_{cv}\tau_x(k_xs_y-k_ys_x)
\nonumber\\
&+\eta\frac{\mathcal A^2}{\Omega}
\left[
\kappa_c\frac{1+\tau_z}{2}
+\kappa_v\frac{1-\tau_z}{2}
\right]s_z .
\label{eq:kp4_floquet_main}
\end{align}
Here $\tau_i$ act in the conduction/valence sector, while $s_i$ act on the Kramers-doublet index. The coefficients $\kappa_c$ and $\kappa_v$ are obtained from the full 12-band effective Floquet Hamiltonian before projection. Their explicit expressions and derivation are given in the Supplemental Material.

Focusing on the conduction doublet, we define the signed light-induced spin splitting at $\Gamma$ as $\Delta E_c=E_{c,\uparrow}-E_{c,\downarrow}$. At leading order in $1/\Omega$, the splitting is
\begin{align}
\Delta E_c
={}&
-\frac{\eta \mathcal A^2}{8\Omega r_-}
\Big\{
(r_--d_-)(v_1^2-2v_2^2)
\nonumber\\
&+2t_{\rm soc}\left[
(2\lambda_{\rm on}-3r_--d_-)v_1
+4\lambda_{\rm on}v_2
\right]
\nonumber\\
&-t_{\rm soc}^2(5r_-+3d_--4\lambda_{\rm on})
\Big\},
\label{eq:kp_split_main}
\end{align}
where $d_-=\Delta_{\rm cf}-\Delta_{\mu L}-\lambda_{\rm on}/2$ and $r_-=\sqrt{d_-^2+2\lambda_{\rm on}^2}$. This expression contains onsite, interatomic, and mixed SOC contributions to the Floquet spin splitting. For $\Delta_{\rm cf}-\Delta_{\mu L}>0$, the weak-SOC expansion shows that the pure onsite-SOC contribution starts at quadratic order in $\lambda_{\rm on}$, whereas the interatomic-SOC contribution enters linearly in $t_{\rm soc}$ at leading order. In particular, for $\lambda_{\rm on}=0$, Eq.~(\ref{eq:kp_split_main}) reduces to $\Delta E_c=+\eta(\mathcal A^2/\Omega)(v_1t_{\rm soc}+t_{\rm soc}^2)$. These results explain the much stronger sensitivity of the spin splitting to interatomic SOC found in the tight-binding calculations, while also showing that onsite SOC alone can produce a smaller but nonzero splitting. Reversing the light helicity, $\eta\rightarrow-\eta$, reverses the sign of the splitting.

\begin{figure}[t]
	\centering
	\includegraphics[width=0.48\textwidth]{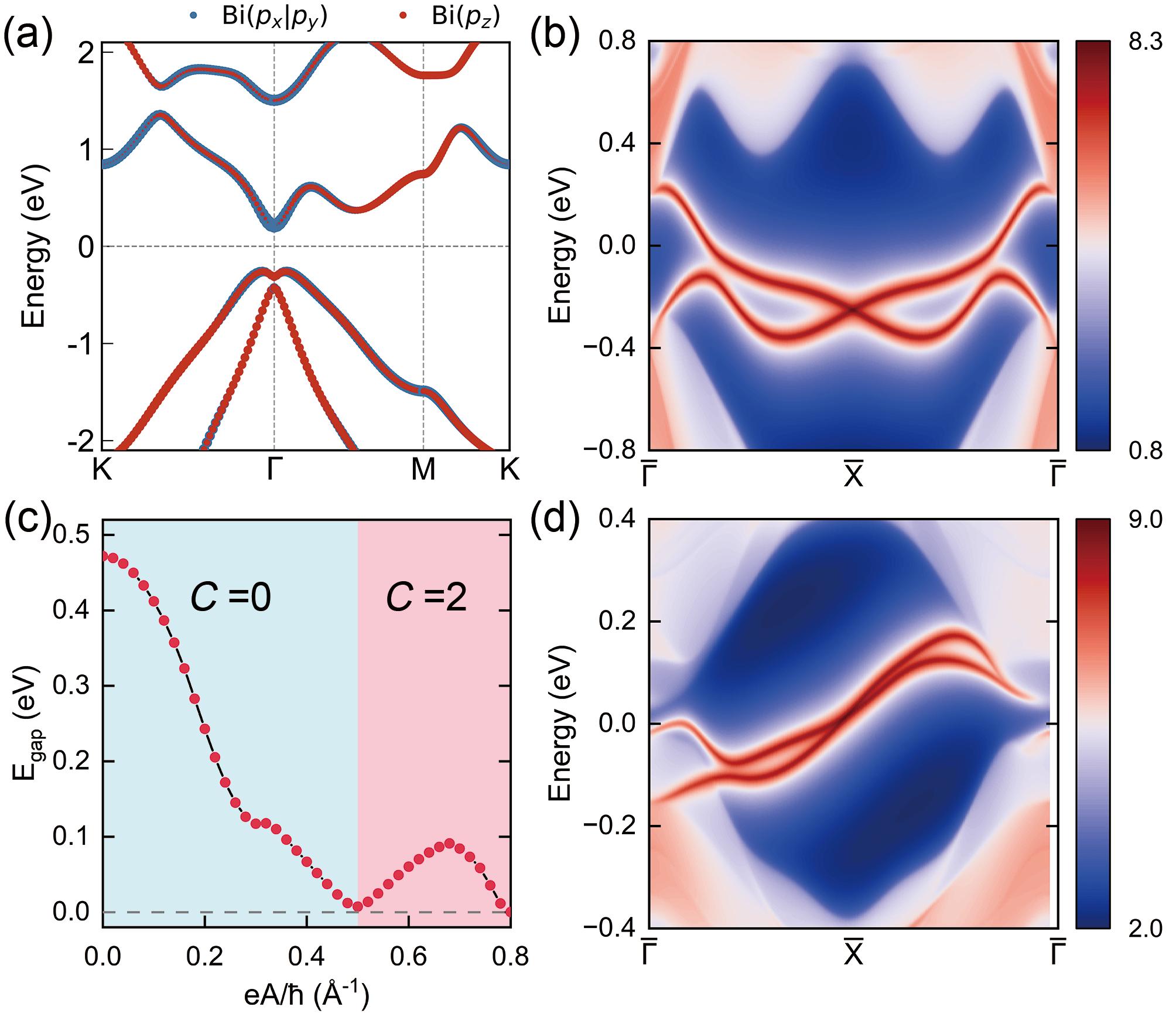}
	\caption{(a) Orbital-resolved band structure of the buckled Bi monolayer including SOC. (b) Edge spectrum of the Bi monolayer. (c) Evolution of the global bulk gap and the Chern number versus light amplitude for the Bi monolayer under RCPL at fixed frequency. (d) Edge spectrum of the driven Bi monolayer at a representative light amplitude in the $C = 2$ region.}
	\label{fig:fig4}
\end{figure}

We next examine these light-induced phase transitions in realistic materials using first-principles calculations for representative buckled group-V monolayers. We take a buckled bismuthene monolayer as a representative example~\cite{reis2017bismuthene, nouri2018topological, peng2024photoinduced}. Figure~\ref{fig:fig4}(a) shows the band structure with SOC. The bands near the Fermi level contain contributions from all three Bi $p$ orbitals, motivating a spinful multiorbital description. Owing to the strong intrinsic SOC of Bi, a band inversion occurs at the $\Gamma$ point, making the bismuthene monolayer a QSH insulator. This is directly confirmed by a pair of gapless helical edge states crossing the bulk gap in Fig.~\ref{fig:fig4}(b). Figure~\ref{fig:fig4}(c) shows the evolution of the bulk gap and Chern number as a function of light amplitude under right-handed CPL at a fixed frequency. Beyond a critical amplitude, the system undergoes a topological phase transition into a light-induced quantum anomalous Hall (QAH) phase with $C=2$, and the corresponding edge spectrum in Fig.~\ref{fig:fig4}(d) shows two chiral edge states. This behavior is consistent with the theoretical model analysis for a QSH initial phase.

We also examine the SbBi monolayer. Unlike the Bi monolayer, SbBi shows no corresponding band inversion and has a band gap of about $0.38$~eV. Our calculations show that under CPL, SbBi still undergoes two consecutive light-induced topological phase transitions, with the Chern number evolving from $C=0$ to $C=1$ and then to $C=2$, as shown in Fig.~S6. The first-principles calculations reproduce the single and successive transition pathways found in the TB model.

\textit{Conclusion.---}
We have developed a multiorbital spinful TB model for buckled honeycomb monolayer, incorporating both onsite and interatomic SOC. Under CPL, the equilibrium higher-order topological and QSH phases exhibit distinct Floquet topological transitions driven by light-induced band inversions. In addition, the light-induced spin splitting is strongly sensitive to the microscopic form of SOC. A minimal symmetry-constrained Floquet $k\cdot p$ model shows that, in the weak-SOC regime and to leading order in $1/\Omega$, the interatomic-SOC contribution to this splitting begins at linear order in its strength, whereas the onsite-only contribution begins quadratically. These different leading behaviors reflect the distinct roles of onsite and interatomic SOC in the Floquet response and highlight the importance of their microscopic form in light-induced spin splitting. First-principles calculations for Bi and SbBi monolayers further demonstrate the feasibility of these transition pathways in realistic group-V materials. Our results therefore connect light-induced spin splitting with tunable Floquet topology and provide a route for controlling chiral topological states in 2D materials.

\textit{Data availability}---The data that support the findings of this article are not publicly available. The data are available from the authors upon reasonable request.

\textit{Acknowledgements}--- We acknowledge support from Canada Excellence Research Chairs Program for Topological Quantum Matter, Diputaci\'on Foral de Gipuzkoa Programa Mujeres y Ciencia, PID2025-172166NB-C22 and the Europa Excelencia program (Project EUR2026-179096) funded
by MICIU/AEI/10.13039/501100011033. 

\nocite{perdew1996generalized,kresse1993initio,kresse1996efficiency,kresse1996efficient,kresse1999ultrasoft,wang2021vaspkit,pizzi2020wannier90,wu2018wanniertools,kane1957band,luttinger1956quantum,zhang2023magnetickp}
\bibliography{references}
\end{document}